\documentclass{egpubl}
\usepackage{gch2026}
 
\WsSubmission      
\makeatletter
\def\ps@titlepage{\let\@mkboth\@gobbletwo
 \def\@oddhead{\raisebox{\z@}[8pt][1pt]{\parbox{\textwidth}{\small
   \parbox[t]{\textwidth}{\sloppy\raggedright
     \mbox{}\hfill {\itshape Preprint}\\
     \p@ConfEditors{} \p@ConfEditorStrg}}%
 }%
}
 \def\@oddfoot{}
 \let\@evenhead=\@oddhead
 \let\@evenfoot=\@oddfoot
 \let\sectionmark=\EmptySectionmark
 \let\subsectionmark=\EmptySubsectionmark
}
\def\ps@headings{\let\@mkboth\markboth
 \def\@oddhead{}
 \def\@oddfoot{}
 \def\@evenhead{}
 \def\@evenfoot{}
 \def\sectionmark##1{}
 \def\subsectionmark##1{}}
\makeatother
\copyrightTextTitPag{}
\copyrightTextRunPag{}

\usepackage[T1]{fontenc}
\usepackage{dfadobe}  

\biberVersion
\BibtexOrBiblatex
\usepackage[
backend=biber,
bibstyle=EG,
citestyle=alphabetic,
backref=true,
url=false,
eprint=false,
giveninits=true, 
date=year 
]{biblatex} 
\AtEveryBibitem{%
  \clearname{editor}%
}

\electronicVersion
\PrintedOrElectronic
\ifpdf \usepackage[pdftex]{graphicx} \pdfcompresslevel=9
\else \usepackage[dvips]{graphicx} \fi

\usepackage{egweblnk} 
\usepackage{hyperref}

\usepackage[acronym]{glossaries} 
\newacronym{hog}{HOG}{Histogram of Oriented Gradients}
\newacronym{som}{SOM}{Self-Organizing Map}
\newacronym{ar}{AR}{Augmented Reality}
\newacronym{vr}{VR}{Virtual Reality}
\newacronym{mrtk3}{MRTK 3}{Mixed Reality Toolkit}
\newacronym{tui}{TUI}{Tangible User Interface}
\newacronym{hmd}{HMD}{Head Mounted Display}
\glsenableentrycount
\glsdisablehyper

\usepackage{xcolor}

\renewcommand{\omit}[1]{\textcolor{lightgray}{}}

\title[Interactive Exploration in AR]%
      {Interactive Exploration of Ornaments on Pre-Columbian Pottery\\in Augmented Reality}

\author[F. Wachter \& S. Lengauer]
{\parbox{\textwidth}{\centering F. Wachter$^{1}$\orcid{0009-0008-9379-8555}
        and S. Lengauer$^{1}$\orcid{0000-0001-5136-4320} 
        }
        \\
{\parbox{\textwidth}{\centering $^1$Graz University of Technology, Institute of Visual Computing, Graz, Austria
       }
}
}

\begin{document}

\teaser{
\bgroup
\def\imageheight{4.8cm}
 \includegraphics[height=\imageheight{}]{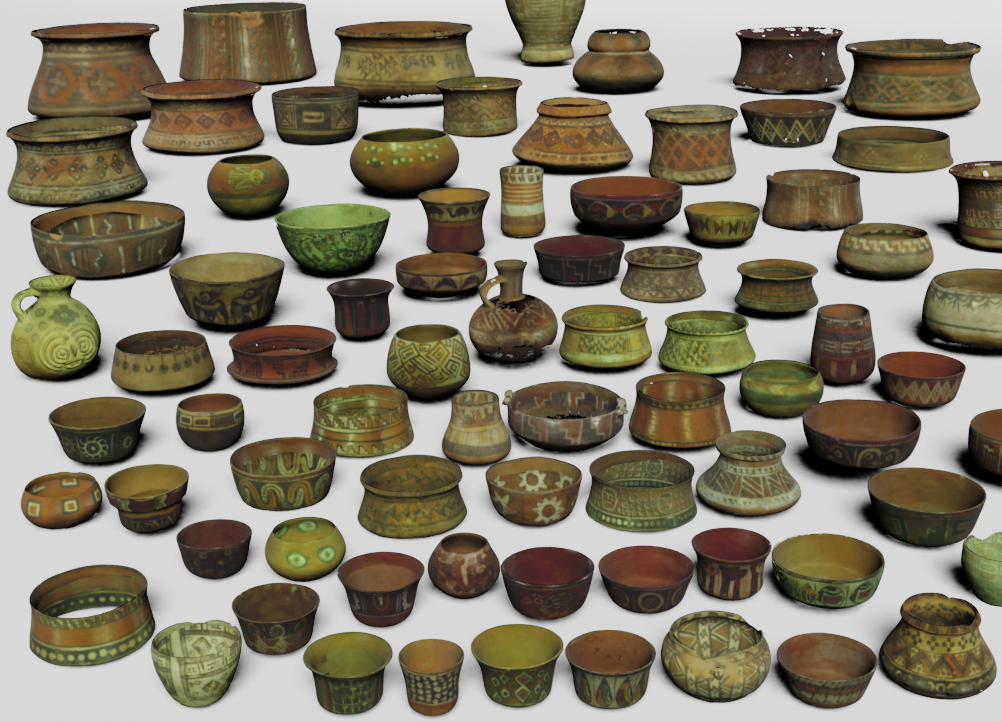} \hspace{1mm}
 \includegraphics[height=\imageheight{}]{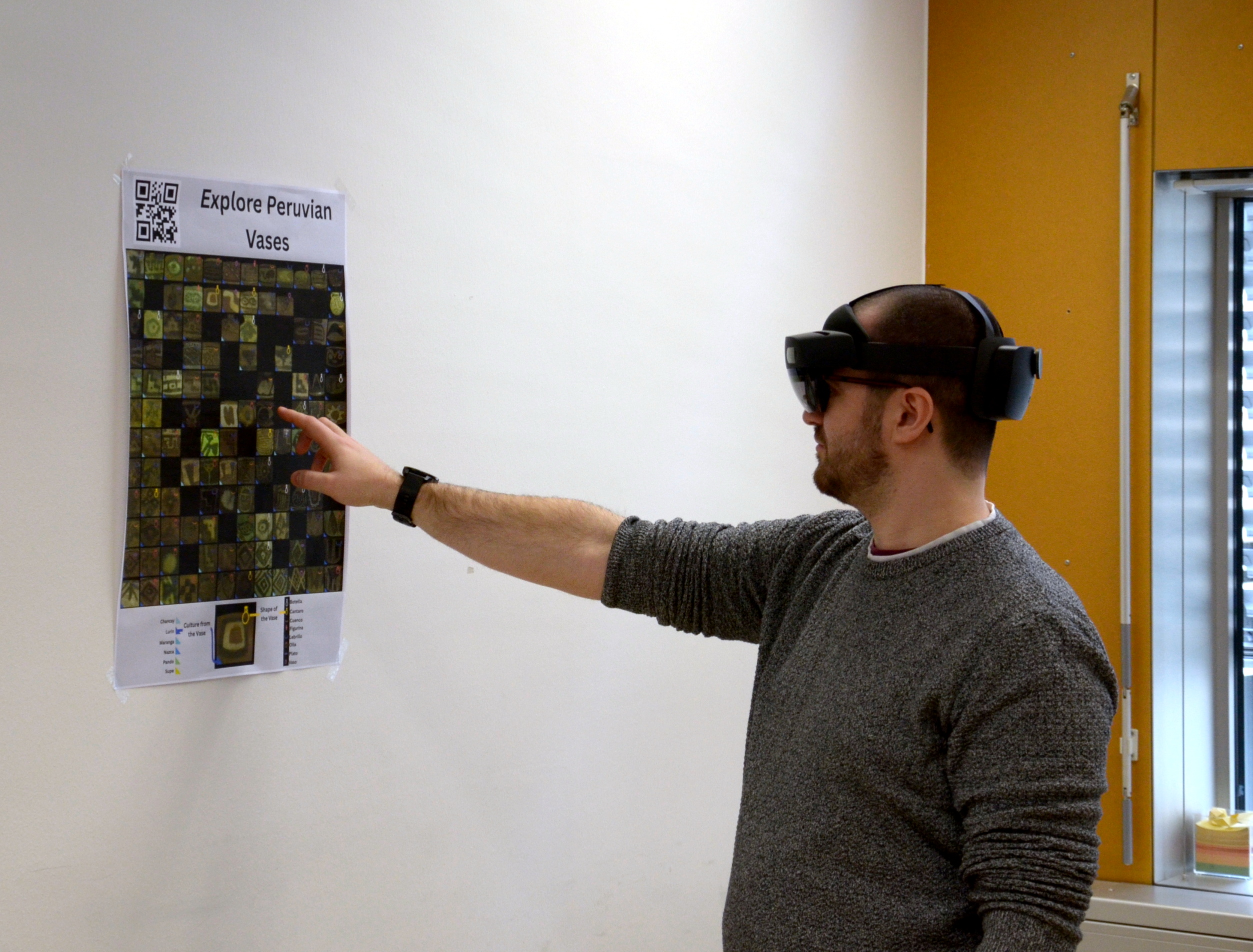}\hspace{1mm}
 \includegraphics[height=\imageheight{}]{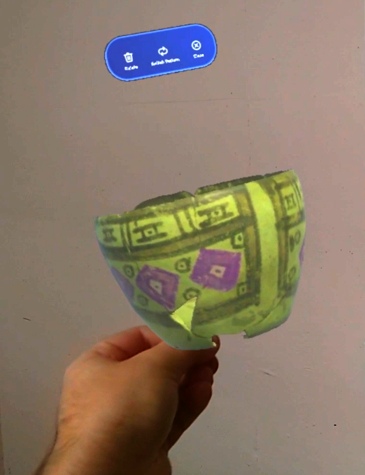}
 \centering
  \caption{With our \cgls{ar} vessel explorer setup, users can explore a dataset of Pre-Columbian pottery (left), guided by a poster (middle) which acts as a \cgls{tui}. 
  The 3D vessels are displayed in \cgls{ar}, with custom highlights indicating different distinguishable surface ornaments (right). 
  }
\label{fig:teaser}
\egroup
}

\maketitle
\begin{abstract}
Through technological advancements \acrlong{vr} and \acrlong{ar} have been established 
as popular tools for engaging and immersive setups in both online exhibitions and conventional museums. 
They allow visitors a direct and immersive interaction with fragile exhibits which are usually only viewable through safety glass. 
We design and implement a concept which combines an \acrlong{ar} application with a real world interface in the form of an overview poster. 
This poster, showing a collection of cultural heritage artifacts organized by their their respective similarities  
acts as the 
main interface for object selection and navigation. 
As we rely on a setup with a \acrlong{hmd}, the user's hand are free to directly interact with the objects in an intuitive fashion. 
We reason that this hybrid of an haptic interface paired with purely virtual objects allows for an engaging and immersive exploration process suitable for both novice museum visitors and domain experts. 
This hypothesis is put to the test through a respective prototype implementation 
operating on a faceted dataset of Pre-Columbian pottery. 
Preliminary feedback from pilot testers was predominantly positive and indicates the potential of the setup. 


\end{abstract}  
\glsresetall
\section{Introduction}
Digital technologies are reshaping how cultural heritage is analyzed, communicated, and experienced. 
Among them, \cgls{vr} and \cgls{ar} stand out 
as a means of dissemination as 
they allow museum visitors 
to experience exhibits it in an unprecedented immersive fashion -- complex cultural data, once confined to static displays or dense academic texts, can unfold dynamically in space, linked directly to the artifacts from which they originates~\cite{Bekele18,Boboc22}. 
%
While \cgls{vr} comes with a higher degree of immersion~\cite{Jin24} (inducing a higher cognitive load), \cgls{ar} has been shown to achieve the highest learning performance in museum settings~\cite{Agostinelli26}. 
A concept that is oftentimes explored in the context of virtual museum is the seamless unification of the virtual with the physical world through so called \cglspl{tui}, which support the navigation and modification of the digital content~\cite{hulusicTangibleUserInterfaces2023}. 
It plays into the core idea of \cgls{ar} as it allows users to literally grasp data with their hands~\cite{shaerTangibleUserInterfaces2010}. 
\cglspl{hmd} constitute a decent means to support such explorations as they leave users' hands free for such interactions. 



In the presented work we explore the potential of an 
\cgls{ar}-based exploration system using the Microsoft HoloLens~2 for archaeological pottery objects. 
To this end, we use a very faceted dataset of ceramic vessels~\cite{lengauerBenchmarkDatasetRepetitive2021} from ancient Peru which reside in the Josefina Ramos de Cox museum in Lima, where they have also been digitized. 
The lavish decorative motifs of these vessels (Fig.~\ref{fig:teaser}, left) are aesthetically significant and carry cultural meaning, but traditional exhibition formats convey little of this depth: visitors lack the means to perceive nuances between ornaments, to compare stylistic features across artifacts, or to explore visual variation within a coherent framework. 
While the original objects are fragile and need to be displayed in glass cabinets, \cgls{ar} allows visitors to interact with them in a very intuitive fashion: they can -- almost like with a physical object -- grab, rotate, place or arrange them according to their liking. 
%
Another benefit of \cgls{ar} is that the virtual objects can be modified to educate the interested viewer by, e.g., highlighting a selection of the (suble) surface paintings. 
%
As and entry point and as a means for overview and navigation, we combine the \cgls{ar} application with a \cgls{tui} in the form of a poster, on which we visualize the whole of different surface ornaments within the dataset grouped by similarity. 
%
The current setup lives as a development prototype in a lab settings, which serves to evaluate the general feasibility of the combination of the different modalities. 
Preliminary feedback from fellow researchers testing the setup was predominantly positive and promotes plans for further evaluation studies and ultimately the installment in an actual museum. 




\section{Related Work}

Surveys map a broad design space of \cgls{ar} for cultural heritage~\cite{Bekele18}, and meta-analytic evidence attests positive effects of immersive media on museum learning~\cite{Zhou22}. 
Situatedness matters empirically: identical \cgls{ar}-augmented posters yield significantly higher learning motivation, effectiveness, and satisfaction on-site than off-site, indicating that the physical anchor itself contributes to the outcome~\cite{Chiang23}. Yi and Kim~\cite{YiKim21} distinguish six artifact-viewing experience types, among which ours constitutes an exploring experience, with presence, flow, and natural interaction as the qualities it must afford.


Within museum settings, \cgls{ar} is mostly 
employed as storytelling or gamification device.
Xu et al.~\cite{Xu24b}, e.g., explore the potential for \cgls{ar} with a mobile solution for a Chinese heritage site, while O'Dwyer et al.~\cite{odwyer_volumetric_2021} present a prototype installation for the Library of the Trinity College Dublin. 
Generally, things like game-like dialogs, virtual avatars, and virtual navigation aids are used to guide users through an exhibition~\cite{Liu24}.
%
%
Analytical exploration of collections, the family to which our system belongs, is rarer and exemplified by immersive geometry- and image-based model inspection~\cite{Farras21} and immersive graph exploration~\cite{Baikova24}.
Orthogonal to what such applications show is the physical interface through which visitors access them. 
The \emph{MagicBook} by Billinghurst et. al.~\cite{Billinghurst01} established printed matter as an interface into \cgls{ar}, a lineage continued by \cgls{ar}-enhanced pop-up books~\cite{Huang20}. 
The survey of Duranti et. al.~\cite{Duranti24}, evaluating over 120 tangible and embodied museum installations attests the maturity of this design space. 
Tangible \cgls{ar} controls measurably increase motivation and engagement in heritage learning~\cite{Xu24a}. 

Our setup differs from these strands in how the physical and the virtual are coupled. Conceptually closest is the \emph{Surprise Machines} installation by Rodighiero et al.~\cite{Rodighiero22}, which likewise arranges an entire museum collection by visual similarity into an interactive spatial map, yet remains bound to a screen. 
Other works~\cite{Billinghurst01,Huang20}
use printed 
components
as physical anchor, but they employ it as a narrative carrier rather than as an overview of a corpus.
Similarly, the \cgls{ar}-augmented posters of Chiang et al.~\cite{Chiang23} act as scannable content triggers rather than as a navigable index. 
To our knowledge, no existing museum \cgls{ar} setup employs 
an overview 
poster as its central navigation device: ours provides an at-a-glance similarity layout of the ornament corpus, a \cgls{tui} for indexing, 
and a virtual 3D visualization, 
while remaining legible to bystanding visitors outside the virtual scene.

\section{Vessel Explorer Setup}
The proposed system consists of three building blocks: (1) a preprocessed dataset of vessel models with isolated ornament-highlight meshes, (2) an AR application on the HoloLens~2 for viewing and manipulating the vessels, and (3) a printed poster that indexes the ornament corpus and drives the interaction. 

\paragraph*{Pre-Columbian Pottery Dataset}

\begin{figure}
    \centering
    \includegraphics[width=.49\linewidth]{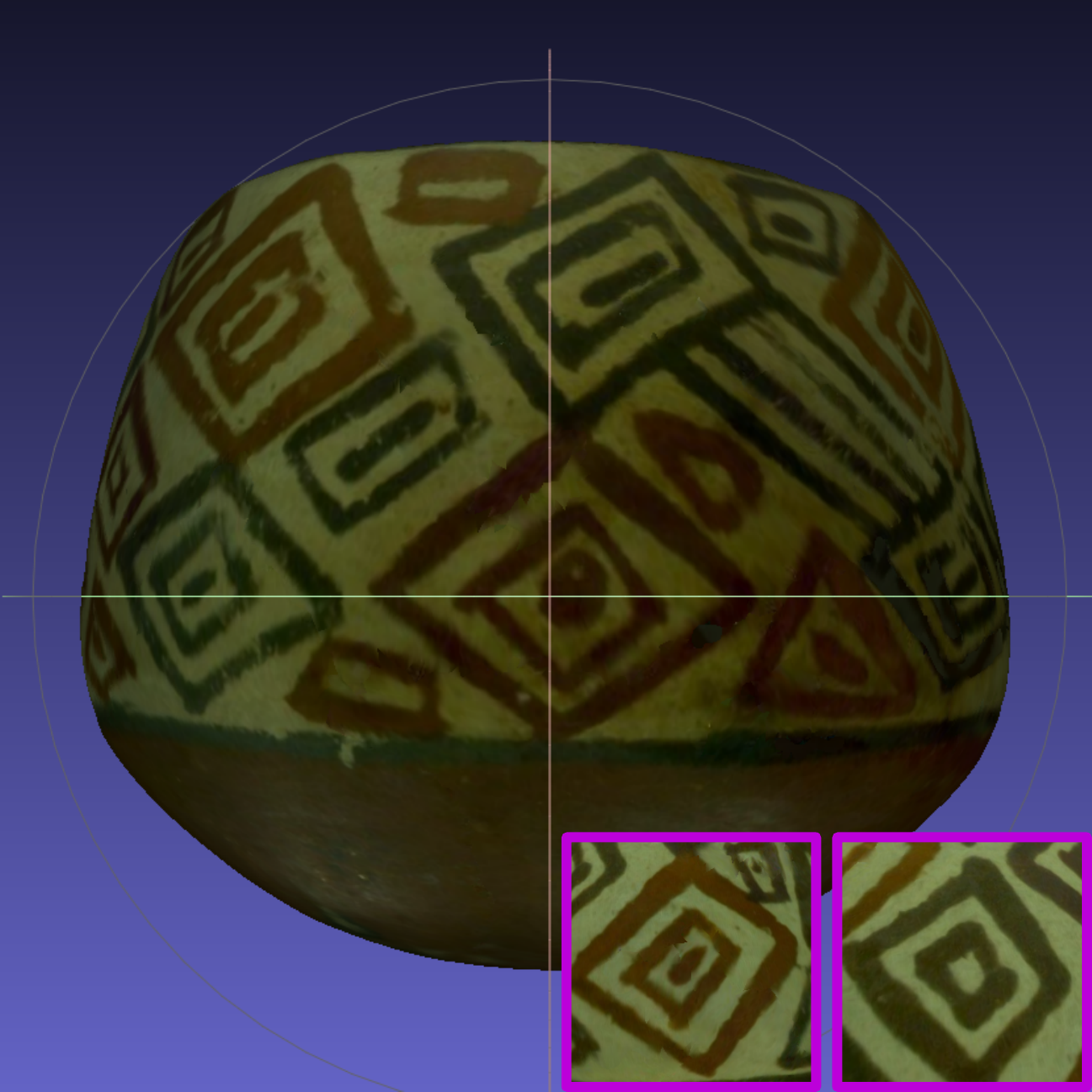}
    \includegraphics[width=.49\linewidth]{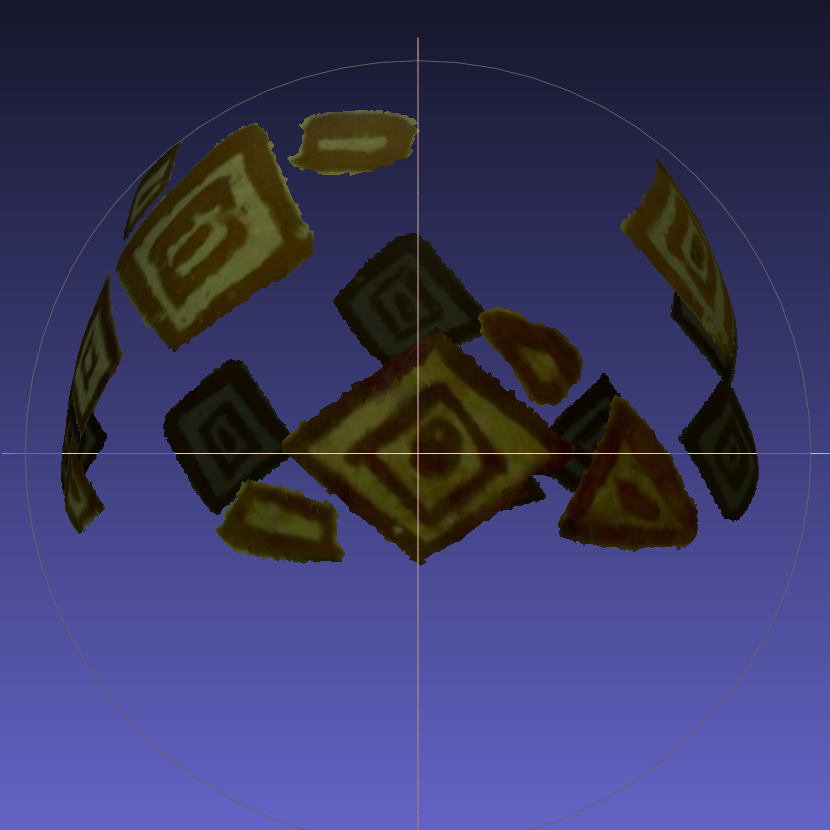}
    \caption{3D model of a Lebrillo 
    with two distinguishable ornament classes (left) and annotated instances of the first class (right).}
    \label{fig:data-sample}
\end{figure}

The benchmark dataset on painted pottery of pre-Columbian cultures~\cite{lengauerBenchmarkDatasetRepetitive2021} constitutes the data basis for our prototype installation. %
It comprises scanned, textured 3D models of 82 ancient Pre-Columbian vessels of the Chancay and Lurín cultures, face-level annotations of their repetitive surface ornaments and a representative close-up image for each (Fig.~\ref{fig:data-sample}). 
In total there are 102 classes of distinguishable ornaments for which a total of 2,529 instances are annotated. 



\paragraph*{Visualization in AR}

\begin{figure}
    \centering
    \includegraphics[height=4.1cm]{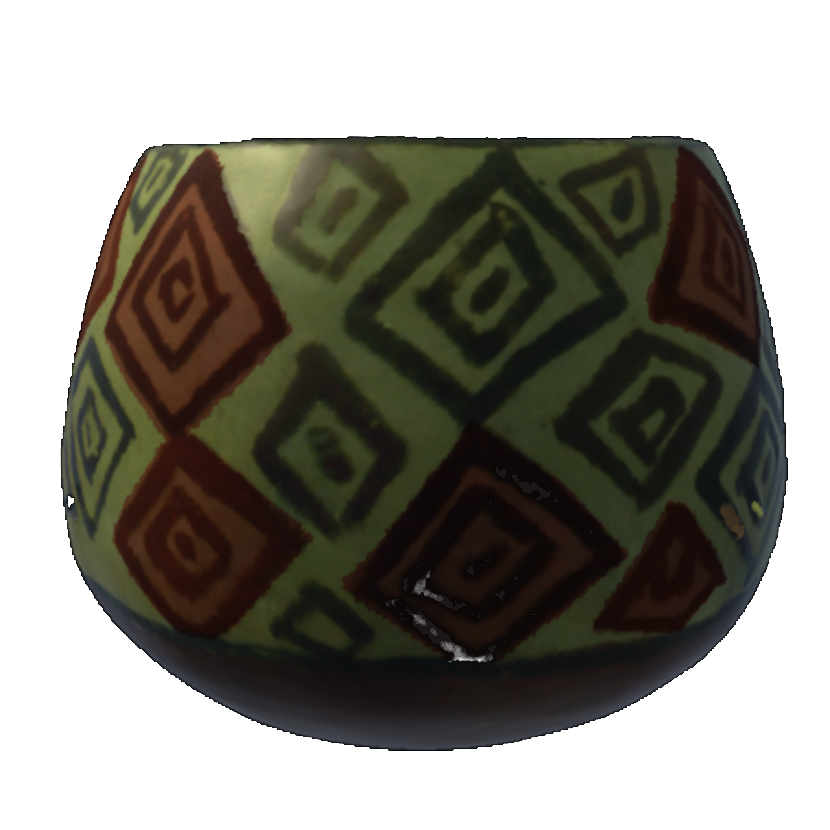}
    \includegraphics[height=4.1cm]{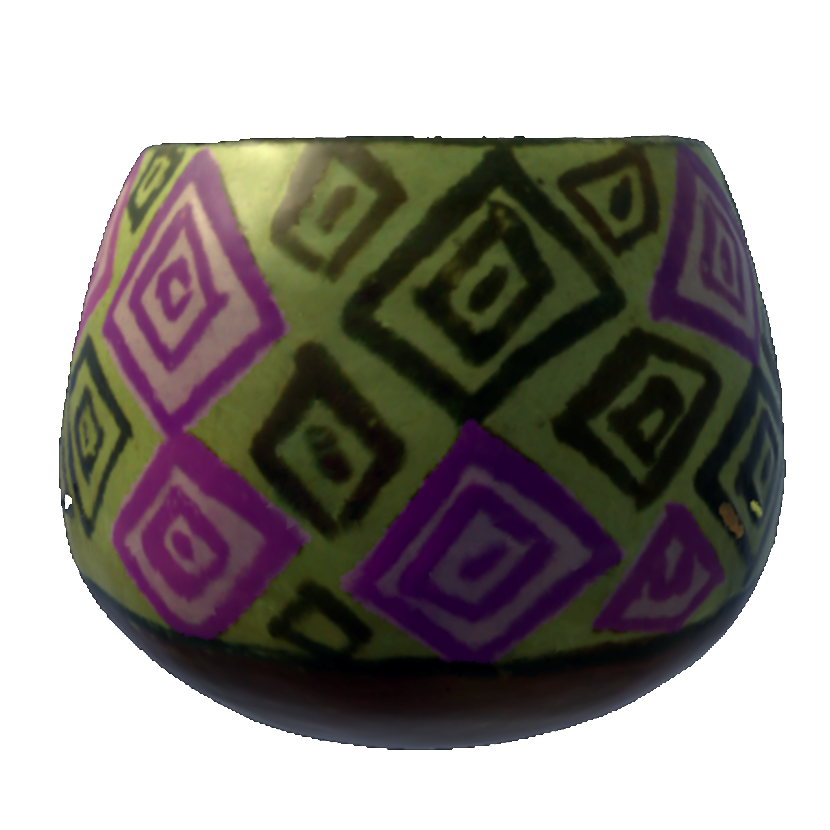}
    \caption{
    Instances of a selected group of ornaments, highlighted by altering the color ting (left) and by superimposing a semi-transparent highlight layer (right).
    }
    \label{fig:ar-vis}
\end{figure}

The core of the installation is the visualization of said vessel models in \cgls{ar}. 
%
Regarding hardware, we use the Microsoft HoloLens~2, building on the \cgls{mrtk3}. 
Through interaction with the physical poster, a user is able to spawn a number of 3D models. 
Interaction with those relies on the device's articulated hand tracking: users pinch and drag to move a vessel, pinch with both hands to scale it, and rotate their hands to rotate it (Fig.~\ref{fig:teaser}, right). 
A direct manipulation that comes close to physically handling the object. 
A hand-tracked on-vessel menu floats above each vessel and is toggled with a one-handed double-tap. It offers two functions: cycling through all annotated ornaments of the current vessel without reloading the model, and removing the vessel from the scene to avoid clutter and preserve performance when many objects have been spawned. 
All ornaments of the currently-selected class are visually indicated though respective highlights. 
Both varying the texture itself (Fig.~\ref{fig:ar-vis}, left) and superimposing a semi-transparent highlight layer (Fig.~\ref{fig:ar-vis}, right) have been evaluated. 
As the prior turned out to be too subtle and introduces inconsistencies between objects, the latter version was used for all experiments. 
%
%
With this solution the annotated region is clearly emphasized while the underlying original decoration remains fully legible, with no visual occlusion.


\begin{figure}[ht!]
    \centering
    \includegraphics[width=\linewidth]{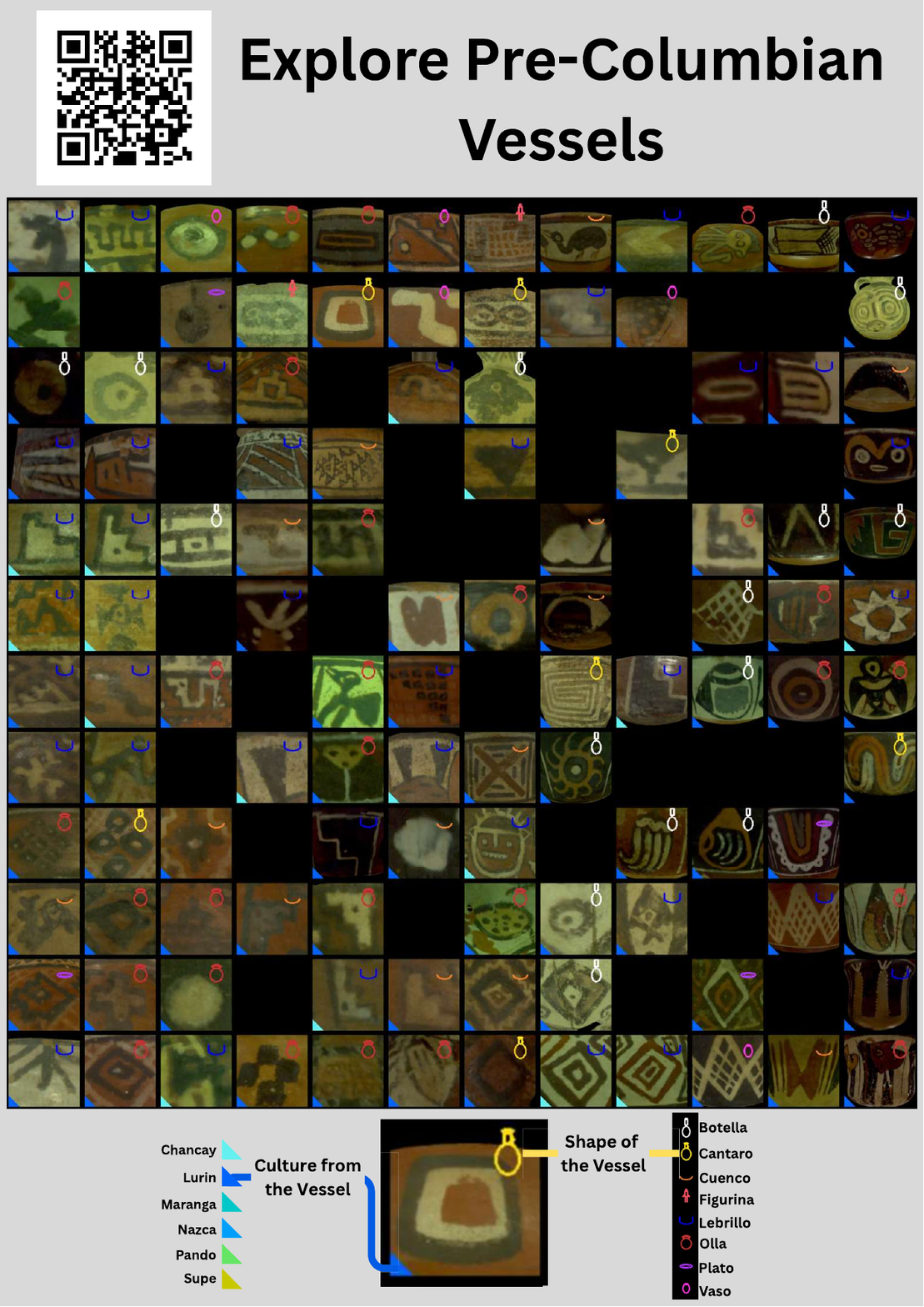}
    \caption{Print version of the poster used as \cgls{tui} for object/item selection. 
    Besides all pattern archetypes featured in a \cgls{som} it features the QR code for spatial tracking and a 
    legend at the bottom which indicates related metadata (vessel shape / associated culture).}
    \label{fig:poster}
\end{figure}

\paragraph*{Poster Design}
As the tangible adversary to the virtual word we design a poster, serving as a physical interface for selecting the vases to display and giving an initial overview of the variety and variability in the dataset as a whole. 
To this end, we use the images of the 102 ornament classes, which we arrange in similarity-driven fashion. 
Concretely, we structure them in \cgls{som}~\cite{Kohonen01}, which are known to be a valid tools for AR applications~\cite{Felbrich18}.
This approach needs a numeric representation of the items which ideally reflects their respective similarities. 
To obtain such representations, we employ the 
\cgls{hog} feature descriptor~\cite{dalalHistogramsOrientedGradients2005}, which captures local shape and structure.  
Images exhibiting similar ornaments are thus mapped to nearby cells of a 2D grid as depicted in Fig.~\ref{fig:poster}. 

Since visual similarity alone does not convey archaeological context, the map is enriched with metadata on the \emph{cultural origin} and \emph{vessel shape} for each ornament. 
After testing different designs (see supplementary material), we decided to indicate those properties with subtle color-coded glyphs in the corners of each image cell. 
%
Tapping a cell spawns the associated 3D vessel at a defined position relative to the user, with the corresponding ornament highlight already activated; the on-vessel menu then allows cycling through the vessel's further ornaments. 


\section{Experimental Results and Discussion}

To date, a usability study with actual potential museum visitors was beyond the scope of the project. 
We did, however, develop the prototype implementation up to a stable state which allows further testing.
To this end, the poster (c.f. Fig.~\ref{fig:poster}) was printed in DIN A1 size in order to evaluate the applicability of the setup as a whole. 


Articulated hand tracking proved central to the experience: pinching, dragging, and rotating the virtual vessels resembles physical handling. This is an alignment with the object-centered goals of heritage visualization that gaze- or controller-based input does not offer. 
The HoloLens 2's compute headroom moreover permitted fluent handling of high-resolution models with about 130K faces. 
In test setups, running the application on commodity hardware, we were able to spawn up to 15 
objects plus highlights without any noticeable performance issues. 
One of the next steps includes to deploy to application to the HoloLens for a more robust and independent setup. 
The detailed side-by-side comparison of similar ornaments shown on different vessels proved one of the key features of the setup (see video in the supplementary material). 
Altough intended as dissemination vehicle for the general public, these features all potentially qualifies it as 
%
an immersive analysis tool for domain researchers. 

%
%
\omit{\paragraph*{Limits of the \cgls{som} Pipeline}
\cgls{hog} features encode local gradient structure but ignore color, although coloration of both ornament and vessel is archaeologically informative. Deep image embeddings -- as now standard in motif detection on this very corpus~\cite{Sepulveda24} -- or color-augmented descriptors would likely sharpen the clustering. Moreover, our assessment of map quality was purely qualitative; quantitative cluster validity measures and, more importantly, a user study on whether the map layout matches perceived ornament similarity remain open. The metadata encodings likewise await empirical comparison; our analysis suggests a genuine design tension between legibility for novices (variant 4) and visual economy (variant 6).}
%
While the \cgls{som} provides good oversight for the given dataset with 103 ornament classes, a redesign -- e.g., a design with aggregated previews -- could be necessary if the number of items is drastically increased. 
The most pressing future work, however, is an evaluation on actual end users. 
In the scope of this we intend to answer questions such as: (1) how much onboarding is necessary for (in)experienced users / how intuitive is the poster metaphor; (2) how effective is it for conveying knowledge (i.e., learning); or (3) how effective is it for complex analysis processes.



\section{Conclusion}
In this work we presented an \cgls{ar} setup for the Microsoft HoloLens~2 that enables the interactive exploration of painted ornaments of ancient Pre-Columbian pottery. 
It combines both the virtual and the physical world by using printed poster as the entry point and  
also acting as a \cgls{tui}, guiding the exploration. 
This combination of a zero-cost physical overview and in-headset 3D exploration offers a practical template for engaging \cgls{ar} experiences in museums. 
While it has been developed and tested with one particular dataset, the concept itself is readily transferable to any object collections with associated 3D objects, metadata and measurable between-subject similarities. 
As the technical requirements have been evaluated and ascertained through the prototype, the most essential next step is the evaluation of its usability and effectiveness in conveying relevant information in museum settings.




\printbibliography

@inproceedings{dalalHistogramsOrientedGradients2005,
	title = {Histograms of oriented gradients for human detection},
	volume = {1},
	issn = {1063-6919},
	url = {https://ieeexplore.ieee.org/abstract/document/1467360},
	doi = {10.1109/CVPR.2005.177},
	eventtitle = {{IEEE} Computer Society Conference on Computer Vision and Pattern Recognition},
	pages = {886--893 vol. 1},
	booktitle = {{CVPR}'05},
	author = {Dalal, N. and Triggs, B.},
	urldate = {2026-07-01},
	date = {2005-06},
	note = {{ISSN}: 1063-6919},
}

@inproceedings{Liu24,
	title = {Demonstration of playful interaction patterns for head-mounted device-based {AR} experiences in cultural heritage},
	doi = {10.2312/gch.20241269},
	booktitle = {Eurographics workshop on graphics and cultural heritage ({GCH})},
	publisher = {The Eurographics Association},
	author = {Liu, Yu},
	date = {2024},
}

@article{lengauerBenchmarkDatasetRepetitive2021,
	title = {A Benchmark Dataset for Repetitive Pattern Recognition on Textured 3D Surfaces},
	volume = {40},
	rights = {© 2021 The Author(s) Computer Graphics Forum © 2021 The Eurographics Association and John Wiley \& Sons Ltd. Published by John Wiley \& Sons Ltd.},
	issn = {1467-8659},
	url = {https://onlinelibrary.wiley.com/doi/abs/10.1111/cgf.14352},
	doi = {10.1111/cgf.14352},
	pages = {1--8},
	number = {5},
	journaltitle = {Computer Graphics Forum},
	author = {Lengauer, Stefan and Sipiran, Ivan and Preiner, Reinhold and Schreck, Tobias and Bustos, Benjamin},
	urldate = {2026-07-01},
	date = {2021},
	langid = {english},
}

@inproceedings{Felbrich18,
	title = {Self-organizing maps for intuitive gesture-based geometric modelling in augmented reality},
	doi = {10.1109/AIVR.2018.00016},
	pages = {61--67},
	booktitle = {{IEEE} International Conference on Artificial Intelligence and Virtual Reality ({AIVR})},
	author = {Felbrich, Benjamin and Jahn, Gwyllim and Newnham, Cameron and Menges, Achim},
	date = {2018},
}

@article{shaerTangibleUserInterfaces2010,
	title = {Tangible User Interfaces: Past, Present, and Future Directions},
	volume = {3},
	issn = {1551-3955, 1551-3963},
	url = {https://www.emerald.com/fthci/article/3/1-2/1/1320896/Tangible-User-Interfaces-Past-Present-and-Future},
	doi = {10.1561/1100000026},
	shorttitle = {Tangible User Interfaces},
	pages = {1--137},
	number = {1},
	journaltitle = {Foundations and Trends® in Human–Computer Interaction},
	author = {Shaer, Orit and Hornecker, Eva},
	urldate = {2026-07-10},
	date = {2010-03-20},
	langid = {english},
}

@article{hulusicTangibleUserInterfaces2023,
	title = {Tangible User Interfaces for Enhancing User Experience of Virtual Reality Cultural Heritage Applications for Utilization in Educational Environment},
	volume = {16},
	issn = {1556-4673, 1556-4711},
	url = {https://dl.acm.org/doi/10.1145/3593429},
	doi = {10.1145/3593429},
	pages = {1--24},
	number = {2},
	journaltitle = {Journal on Computing and Cultural Heritage},
	shortjournal = {J. Comput. Cult. Herit.},
	author = {Hulusic, Vedad and Gusia, Linda and Luci, Nita and Smith, Michael},
	urldate = {2026-07-10},
	date = {2023-06-30},
	langid = {english},
}

@article{Zhou22,
	title = {A meta-analytic review on incorporating virtual and augmented reality in museum learning},
	volume = {36},
	doi = {10.1016/j.edurev.2022.100454},
	pages = {100454},
	journaltitle = {Educational Research Review},
	author = {Zhou, Yuting and Chen, Juanjuan and Wang, Minhong},
	date = {2022},
}

@article{YiKim21,
	title = {User experience research, experience design, and evaluation methods for museum mixed reality experience},
	volume = {14},
	doi = {10.1145/3462645},
	pages = {48:1--48:28},
	number = {4},
	journaltitle = {{ACM} Journal on Computing and Cultural Heritage},
	author = {Yi, Ji Hyun and Kim, Hae Sun},
	date = {2021},
}

@article{Xu24b,
	title = {{HeritageSite} {AR}: Design and evaluation of a mobile augmented reality exploration game for a chinese heritage site},
	volume = {17},
	doi = {10.1145/3700881},
	number = {4},
	journaltitle = {{ACM} Journal on Computing and Cultural Heritage},
	author = {Xu, Ningning and Li, Yue and Liang, Jiachen and Shuai, Kexiang and Li, Yuwen and Yan, Jiaqi and Zhang, Cheng and Dong, Yiping},
	date = {2024},
}

@article{Xu24a,
	title = {{CubeMuseum} {AR}: a tangible augmented reality interface for cultural heritage learning and museum gifting},
	volume = {40},
	doi = {10.1080/10447318.2023.2171350},
	pages = {1409--1437},
	number = {6},
	journaltitle = {International Journal of Human–Computer Interaction},
	author = {Xu, Ningning and Li, Yue and Wei, Xuanyu and Xie, Leyu and Yu, Lingyun and Liang, Hai-Ning},
	date = {2024},
}

@article{Sepulveda24,
	title = {Repetitive patterns recognition in textures of ancient peruvian pottery},
	volume = {17},
	doi = {10.1145/3694789},
	pages = {55:1--55:20},
	number = {4},
	journaltitle = {{ACM} Journal on Computing and Cultural Heritage},
	author = {Sepulveda, Sebastian and Bustos, Benjamin and Sipirán, Iván},
	date = {2024},
}

@article{Rodighiero22,
	title = {Surprise machines: Revealing harvard art museums' image collection},
	volume = {27},
	doi = {10.1075/idj.22013.rod},
	pages = {21--34},
	number = {1},
	journaltitle = {Information Design Journal},
	author = {Rodighiero, Dario and Derry, Lins and Duhaime, Douglas and Kruguer, Jordan and Mueller, Maximilian C. and Pietsch, Christopher and Schnapp, Jeffrey T. and Steward, Jeff},
	date = {2022},
}

@book{Kohonen01,
	edition = {3rd},
	title = {Self-organizing maps},
	volume = {30},
	doi = {10.1007/978-3-642-56927-2},
	series = {Springer series in information sciences},
	publisher = {Springer},
	author = {Kohonen, Teuvo},
	date = {2001},
}

@article{Jin24,
	title = {Comparative study of {HMD}-based virtual and augmented realities for immersive museums: User acceptance, medium, and learning},
	volume = {17},
	doi = {10.1145/3627164},
	pages = {1--17},
	number = {1},
	journaltitle = {{ACM} Journal on Computing and Cultural Heritage},
	author = {Jin, Yi and Ma, Minhua and Liu, Yun},
	date = {2024},
}

@inproceedings{Huang20,
	title = {Engaging audiences with cultural heritage through augmented reality ({AR}) enhanced pop-up books},
	doi = {10.2312/gch.20201292},
	pages = {53--62},
	booktitle = {Eurographics workshop on graphics and cultural heritage ({GCH})},
	publisher = {The Eurographics Association},
	author = {Huang, Yu and Rodriguez-Echavarria, Karina and Julier, Simon},
	date = {2020},
}

@inproceedings{Farras21,
	title = {Immersive geometry-based and image-based exploration of cultural heritage models},
	doi = {10.2312/gch.20211402},
	pages = {21--30},
	booktitle = {Eurographics workshop on graphics and cultural heritage ({GCH})},
	publisher = {The Eurographics Association},
	author = {Farràs, Alejandro and Comino, Marc and Andujar, Carlos},
	date = {2021},
}

@article{Duranti24,
	title = {Smart objects and replicas: a survey of tangible and embodied interactions in museums and cultural heritage sites},
	volume = {17},
	doi = {10.1145/3631132},
	pages = {7:1--7:32},
	number = {1},
	journaltitle = {{ACM} Journal on Computing and Cultural Heritage},
	author = {Duranti, Daniele and Spallazzo, Davide and Petrelli, Daniela},
	date = {2024},
}

@article{Chiang23,
	title = {Augmented reality supported learning for cultural heritage of taiwan in on-site and off-site environments: The case of a daxi old street},
	volume = {16},
	doi = {10.1145/3589231},
	pages = {1--17},
	number = {3},
	journaltitle = {{ACM} Journal on Computing and Cultural Heritage},
	author = {Chiang, Kuo-Chuan and Weng, Cathy and Rathinasabapathi, Abirami and Chen, Hao and Su, Jin-Hsien},
	date = {2023},
}

@article{Boboc22,
	title = {Augmented reality in cultural heritage: An overview of the last decade of applications},
	volume = {12},
	doi = {10.3390/app12199859},
	pages = {9859},
	number = {19},
	journaltitle = {Applied Sciences},
	author = {Boboc, Răzvan Gabriel and Băutu, Elena and Gîrbacia, Florin and Popovici, Norina and Popovici, Dorin-Mircea},
	date = {2022},
}

@article{Billinghurst01,
	title = {The {MagicBook}: a transitional {AR} interface},
	volume = {25},
	doi = {10.1016/S0097-8493(01)00117-0},
	pages = {745--753},
	number = {5},
	journaltitle = {Computers \& Graphics},
	author = {Billinghurst, Mark and Kato, Hirokazu and Poupyrev, Ivan},
	date = {2001},
}

@article{Bekele18,
	title = {A survey of augmented, virtual, and mixed reality for cultural heritage},
	volume = {11},
	doi = {10.1145/3145534},
	pages = {7:1--7:36},
	number = {2},
	journaltitle = {{ACM} Journal on Computing and Cultural Heritage},
	author = {Bekele, Mafkereseb Kassahun and Pierdicca, Roberto and Frontoni, Emanuele and Malinverni, Eva Savina and Gain, James},
	date = {2018},
}

@inproceedings{Baikova24,
	title = {Immersive exploration of ancestral graphs with {TamVR}},
	doi = {10.2312/gch.20241253},
	booktitle = {Eurographics workshop on graphics and cultural heritage ({GCH})},
	publisher = {The Eurographics Association},
	author = {Baikova, Elizaveta and Schreck, Tobias and Preiner, Reinhold},
	date = {2024},
}

@article{Agostinelli26,
	title = {Comparing virtual and augmented reality applications for museums: User immersion and learning performance},
	volume = {19},
	doi = {10.1145/3811814},
	pages = {1--17},
	number = {2},
	journaltitle = {{ACM} Journal on Computing and Cultural Heritage},
	author = {Agostinelli, Thomas and Ceccacci, Silvia and Generosi, Andrea and Mengoni, Maura},
	date = {2026},
}

\end{document}